\documentclass[
  pra,
  reprint,
  amsmath,amssymb,
  aps,
  floatfix,
  superscriptaddress,
  nofootinbib,
  linknumbers
]{revtex4-2}

\usepackage{graphicx}
\usepackage{bm}
\graphicspath{{./}{../}}

\usepackage[colorlinks=true,
            linkcolor=blue,
            citecolor=blue,
            urlcolor=blue]{hyperref}

\begin{document}

\title{Quantics tensor trains with exchange symmetry: Ground states and
dynamics of the hydrogen molecule}

\author{Qian-Can Chen}
\affiliation{Department of Electrophysics, National Yang Ming Chiao Tung
University, Hsinchu 300, Taiwan}
\affiliation{Department of Physics, National Tsing Hua University, Hsinchu
30018, Taiwan}

\author{Yue Qiu}
\affiliation{Grimwade Centre for Cultural Materials Conservation, School of
Historical and Philosophical Studies, Faculty of Arts, University of
Melbourne, Parkville, VIC 3052, Australia}

\author{Ian P.~McCulloch}
\affiliation{Department of Physics, National Tsing Hua University, Hsinchu
30018, Taiwan}

\author{Chia-Min Chung}
\email{cmchung@nycu.edu.tw}
\affiliation{Department of Electrophysics, National Yang Ming Chiao Tung
University, Hsinchu 300, Taiwan}
\affiliation{Physics Division, National Center for Theoretical Sciences,
Taipei 10617, Taiwan}
\affiliation{Center for Theoretical and Computational Physics, National Yang
Ming Chiao Tung University, Hsinchu 300093, Taiwan}

\date{\today}

\begin{abstract}
Quantics tensor trains represent wave functions on exponentially fine
real-space grids at a cost that grows only logarithmically with the number of
grid points. However, to describe identical particles,
the exchange symmetry has to be imposed properly.
We show that the exchange parity of two identical
particles can be encoded as a $\mathbb{Z}_2$ quantum number of the tensor
train, so that the symmetric or the antisymmetric sector is selected exactly.
We benchmark the method on the low-energy eigenstates and the real-time
dynamics of the hydrogen molecule. Within the Born--Oppenheimer (BO) approximation, we obtain the
singlet ground state and the lowest triplet state in their respective parity
sectors, with energy errors of about $10^{-5}$~hartree at representative bond
lengths. Beyond the BO approximation, we treat the
protons as quantum particles, which
resolves the nuclear zero-point energy and the proton density. For the
real-time dynamics in a laser pulse, the weak-field response is accurately
captured with a modest bond dimension, in excellent agreement with
time-dependent full configuration interaction. In a strong field, which
remains challenging for existing methods, our approach provides converged
results up to intermediate times and captures the ionized
part of the wave function, which contributes substantially to the induced dipole. Our
results provide a reliable benchmark for other approaches, such as
neural-network wave functions.
\end{abstract}

\maketitle

\section{Introduction}
\label{sec:intro}

In the quantics representation, a function of a continuous variable is
discretized on $2^N$ grid points, and the grid index is written in terms of its
$N$ binary digits (bits), each of which resolves one length scale. Compressing
the resulting tensor as a matrix product state
(MPS)~\cite{PhysRevLett.69.2863,SCHOLLWOCK201196} yields the quantics tensor
train (QTT)~\cite{Oseledets2009,Khoromskij2011,Oseledets2013,PhysRevLett.132.056501},
whose length grows only logarithmically with the number of grid points. The
resolution therefore approaches the continuum exponentially in $N$, and the
discretization error can be reduced systematically. The computational cost of the QTT is set by
the bond dimension required for a given accuracy. When the QTT represents the
wave function of a quantum system, its canonical form can be viewed as a
sequence of basis transformations from one length scale to the next, and
truncating the bond dimension retains the most important states at each
scale. In contrast to a conventional basis set, this basis is not fixed
beforehand but is determined during the optimization, so that it is adapted
to the wave function.

Conventional MPS methods in second quantization have been applied to ab initio
electronic systems such as the hydrogen
chain~\cite{PhysRevX.7.031059,PhysRevX.10.031058}. In real space, the density-matrix renormalization group
(DMRG) has been formulated with hybrid grid/basis discretizations based on
gausslets~\cite{10.1063/1.5007066} and with a sliced
basis~\cite{PhysRevLett.119.046401}, and it has been applied to a
one-dimensional diatomic model with quantum nuclei~\cite{PhysRevA.99.022509}.
Orbitals have also been optimized directly in real space on an adaptively
refined multiresolution basis~\cite{10.1021/acs.jctc.3c00732}. The QTT, in
contrast, has so far been applied to quantum systems mostly at the
single-particle and mean-field levels, for example to Schr\"odinger
eigenproblems for harmonic
oscillators~\cite{garciamolina2026comparativestudymatrixproduct} and for
H$_2^+$~\cite{li2026tailoringtensornetworktechniques}, tensorized orbitals for
electronic structure~\cite{PhysRevB.111.245115}, fully numerical
Hartree--Fock~\cite{Haubenwallner_2025}, self-consistent mean-field
theory~\cite{krjp-mn4v}, and the Gross--Pitaevskii
equation~\cite{SciPostPhys.21.2.035,Connor_2026,
boucomas2025quanticstensortrainsolving,zwn1-f981,x5xg-whh1}.

To describe identical particles with a QTT in first quantization, the exchange
symmetry must be imposed properly. The wave function of identical particles
must be symmetric or antisymmetric under their exchange, whereas a QTT
represents a general function of the particle coordinates and does not satisfy
this condition by itself. One way to select an exchange-parity sector is to
add a penalty term proportional to the exchange operator, as in QTT
calculations of trions~\cite{mmwh-bjpn}. Ordering the particle coordinates has
also been used to impose fermionic antisymmetry in a one-dimensional lattice
model~\cite{LiWaintal2026}. Here, we encode the exchange parity as a
$\mathbb{Z}_2$ quantum number of the QTT. This restricts the variational space
to the chosen sector without a penalty term.

The hydrogen molecule is a natural benchmark for this construction. Within the
Born--Oppenheimer (BO) approximation, the protons are fixed and the two
electrons form one pair of identical particles. Accurate ground-state energies are
available~\cite{10.1063/1.1669836,Sims2006}, which allows a stringent test of
the method. Although the molecule contains only two electrons, accurate simulation
of its dynamics can be challenging because of electron correlation. An example
is the response of the stretched molecule to a laser pulse. The stretched bond
leaves the electronic structure strongly correlated. A strong pulse can drive
part of the wave function far from the nuclei, making the response difficult
to describe with standard Gaussian basis
sets~\cite{10.1021/acs.jctc.8b00656,10.1021/acs.jpca.5c00195}. This problem
has recently been addressed with neural-network wave functions, by
time-dependent variational Monte
Carlo~\cite{Nys2024,fu2026stableaccurateelectrondynamics} and by global
spacetime optimization~\cite{Hou_2026}.

In this work, we show that the QTT with the exchange parity as a quantum number
gives accurate results for both the ground states and the real-time dynamics
of H$_2$. Within the BO approximation, the energies of the singlet ground
state and of the lowest triplet state, each obtained in its own parity sector,
reach an accuracy of about $10^{-5}$~Ha over a range of internuclear distances.
When the protons are treated as quantum particles, for which highly accurate
reference energies are also
available~\cite{PhysRevLett.83.2541,Bubin2009,10.1063/1.4948309,
PhysRevA.100.020503,10.1021/cr200419d}, the calculation resolves the nuclear
zero-point energy. For the dynamics in a laser pulse, the weak-field response
is well converged at all times. In a strong field, the results are well
converged up to intermediate times, and they capture both the electrons near
the molecule and the ionized part of the wave function. The convergence can be
verified by increasing the bond dimension, and the results can be improved
systematically. They can therefore serve as a benchmark for other approaches,
such as neural-network wave
functions~\cite{Nys2024,Hou_2026,fu2026stableaccurateelectrondynamics}.

The paper is organized as follows. Section~\ref{sec:qtt} describes the QTT
representation of the wave function and of the Hamiltonian.
Section~\ref{sec:symmetry} shows how the exchange parity becomes a
$\mathbb{Z}_2$ quantum number. Section~\ref{sec:bo} presents the singlet and
triplet states within the BO approximation, and Sec.~\ref{sec:nonbo} the
calculation with quantum nuclei. Section~\ref{sec:dynamics} is devoted to the
real-time dynamics in a laser pulse. Section~\ref{sec:summary} gives a summary
and an outlook.

\section{Quantics representation}
\label{sec:qtt}

A QTT wave function is typically represented in real-space coordinates. Each
coordinate is discretized on a uniform grid of $2^N$ points in a finite box,
$[x_{\min},x_{\max}]$, with grid spacing
$\Delta x=(x_{\max}-x_{\min})/(2^N-1)$. A grid point is labeled by
the binary digits (bits) of its index,
\begin{equation}
  x(b_1,\dots,b_N)=x_{\min}+\Delta x\sum_{n=1}^{N}b_n\,2^{\,n-1},
  \qquad b_n\in\{0,1\},
  \label{eq:quantics}
\end{equation}
where $b_1$ resolves the finest scale and $b_N$ the coarsest. The wave
function is then represented as a QTT, that is, an
MPS~\cite{PhysRevLett.69.2863,SCHOLLWOCK201196} whose physical indices are
the bits of all coordinates,
\begin{equation}
  \psi(b_1,\dots,b_{N_{\rm tot}})
  =\sum_{\{\alpha\}}A^{b_1}_{\alpha_1}A^{b_2}_{\alpha_1\alpha_2}
   \cdots A^{b_{N_{\rm tot}}}_{\alpha_{N_{\rm tot}-1}},
  \label{eq:mps}
\end{equation}
where $N_{\rm tot}$ is the total number of bits of all coordinates, and
the bond dimension $D$ is the dimension of the bond indices $\alpha_i$. Adding
one bit doubles the resolution of the corresponding coordinate but adds only
one tensor to the QTT, so that the resolution can be increased efficiently as
long as the bond dimension remains moderate. The bond dimension controls both the accuracy and the
computational cost.

Similar to the wave function, the Hamiltonian
can be represented as a matrix product operator (MPO), in which each tensor
carries an input and an output bit. We construct the MPO of each term
separately, as described below, and obtain the Hamiltonian as their sum.

The kinetic energy is approximated by finite differences. For
example, the three-point central difference,
$\partial_x^2\psi\to(\psi_{j+1}-2\psi_j+\psi_{j-1})/\Delta x^2$, is accurate
to $O(\Delta x^2)$. In the quantics representation, the shift
$j\to j\pm1$ acts on the bits as a carry operation, and the corresponding
carry operator can be represented exactly by an MPO. The second derivative
along one coordinate is then constructed from the carry operators as an MPO
of bond dimension $3$, independent of $N$. Higher-order finite-difference
formulas can be constructed in the same way. Throughout this work, we use
periodic boundary conditions, although open boundary conditions can also be
implemented.

A potential is diagonal in the grid basis, so its MPO can be obtained from a
QTT function by embedding each of its tensors diagonally in the input and
output bits. We obtain the QTT of each Coulomb term by tensor cross
interpolation (TCI)~\cite{SciPostPhys.18.3.104}, which
constructs it from function evaluations at adaptively chosen pivots and does
not require an analytic form. The bond dimension is chosen large enough that the
estimated interpolation error, relative to the largest sampled magnitude of
the function, is below $10^{-8}$.

The Coulomb interaction diverges where two particles coincide, and we
therefore replace
$1/r$ by $1/\max(r,r_c)$ on the grid, where $r_c=\tfrac{1}{2}(\Delta x^2+\Delta y^2+\Delta z^2)^{1/2}$
is half the diagonal of a grid cell. For two particles on the same grid, any
nonzero separation is at least one grid spacing and therefore larger than
$r_c$, so only coincident grid points are affected. A fixed nucleus does
not lie on a grid point, and the cutoff affects only the few grid points
closest to it. Because $r_c$ is proportional to the grid spacing, the
singularity is resolved progressively as the grid is refined. In practice, the
singularity does not prevent the convergence for the grid spacings considered
in this work.

Ground states are obtained by
DMRG~\cite{PhysRevLett.69.2863,PhysRevB.48.10345,SCHOLLWOCK201196}. A calculation started directly on a fine grid requires many
sweeps and tends to get stuck. We therefore start from a coarse grid
and refine it step by step. At each step, the converged state of the previous
grid is extended onto the finer grid and used as the initial state. The calculations on
the finest grids then require only a few sweeps. The real-time dynamics is
computed with the time-dependent variational principle
(TDVP)~\cite{PhysRevLett.107.070601,PhysRevB.94.165116}. All calculations are
implemented with the Cytnx
library~\cite{SciPostPhysCodeb.53}.

Throughout this work, we use atomic units: lengths are given in units of the
Bohr radius $a_0$, energies in hartree (Ha), and times in $\hbar$/Ha.

\section{Exchange parity quantum number}
\label{sec:symmetry}

Consider a state $\Psi(\mathbf{r}_1,s_1,\mathbf{r}_2,s_2)$ of two identical
particles. A fermionic or bosonic state must satisfy $\hat{P}\Psi=\pm\Psi$,
where the exchange operator $\hat{P}$ is defined by
$\hat{P}\Psi(\mathbf{r}_1,s_1,\mathbf{r}_2,s_2)
=\Psi(\mathbf{r}_2,s_2,\mathbf{r}_1,s_1)$.
The key idea of this work is to encode the exchange parity as a quantum number
of the QTT, so that the wave function is restricted to the even or the odd
parity sector. In the general case, where the spatial and spin degrees of
freedom are coupled, the two spins are represented by two additional bits,
which are treated in the same way as the spatial bits below.
In this work, we consider Hamiltonians that do not couple the spatial and spin
degrees of freedom. The wave function is then a product of a spatial and a
spin part, $\Psi=\psi(\mathbf{r}_1,\mathbf{r}_2)\chi(s_1,s_2)$, and the total
exchange parity is the product of the spatial and spin parities. Fixing the
parity of the spatial part therefore fixes that of the spin part, and we only
need to consider the spatial wave function.

\begin{figure}[tb]
    \centering
    \includegraphics[width=\linewidth]{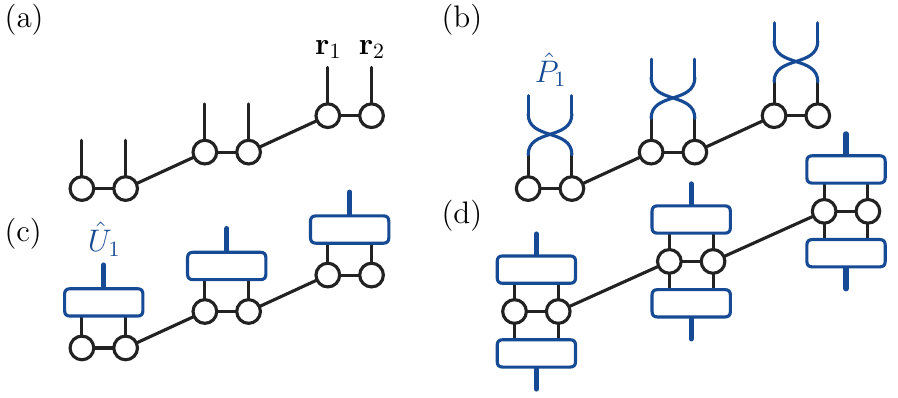}
    \caption{Exchange parity in the quantics encoding.
    (a) The QTT for $\psi(\mathbf{r}_1,\mathbf{r}_2)$: the bits of
    $\mathbf{r}_1$ and $\mathbf{r}_2$ of the same scale sit next to each
    other on the chain, one pair per scale.
    (b) The global exchange operator is a product of local swaps,
    $\hat{P}=\prod_i\hat{P}_i$, each acting on the two bits of one scale.
    (c) Rotating each pair by $\hat{U}_i$ to the eigenbasis of $\hat{P}_i$
    combines it into one site of dimension $4$, on which the local parity is
    well defined; the global parity is then a $\mathbb{Z}_2$ quantum number
    of the chain.
    (d) The Hamiltonian is written in the same basis, with the rotation
    applied to both physical legs of each tensor.}
    \label{fig:parity}
\end{figure}

In the QTT of the spatial wave function, we interleave the bits of
$\mathbf{r}_1$ and $\mathbf{r}_2$ scale by scale, so
that the two bits of the same scale and the same spatial direction are
neighbors on the chain, as illustrated in Fig.~\ref{fig:parity}(a). In this
ordering, the global exchange operator becomes a product of local exchange
operators, $\hat{P}=\prod_i \hat{P}_i$, where $i$ labels a scale and a spatial
direction, and each $\hat{P}_i$ swaps the two bits. The global parity
therefore factorizes into a product of local parities.

We combine the two bits of the same scale into a single index of dimension
$4$, which we refer to as a site, and rotate it by $\hat{U}_i$ to the eigenbasis of $\hat{P}_i$. Each basis
state thus has a well-defined local parity, which can be encoded as a quantum
number that takes the value $0$ for even parity and $1$ for odd parity. This basis consists of three symmetric states, $|00\rangle$, $|11\rangle$, and
$(|01\rangle+|10\rangle)/\sqrt{2}$, with local parity $+1$, and one
antisymmetric state, $(|01\rangle-|10\rangle)/\sqrt{2}$, with local parity
$-1$. The same holds for the spin site in the general case, where the three
triplet states have parity $+1$ and the singlet state has parity $-1$.

Since the global parity is the product of the local parities, the global
quantum number is the sum of the local ones modulo $2$. It is therefore an
additive quantum number of a $\mathbb{Z}_2$ symmetry. Because the Hamiltonian
preserves the exchange symmetry, every tensor conserves this quantum number,
and the variational space contains no component outside the chosen sector.
The tensors also become block sparse, which reduces both the computational
cost and the memory usage. In a ground-state calculation by
DMRG~\cite{PhysRevLett.69.2863,PhysRevB.48.10345,SCHOLLWOCK201196} or a time
evolution by TDVP~\cite{PhysRevLett.107.070601,PhysRevB.94.165116}, a fermionic
or a bosonic state is therefore obtained simply by choosing the parity quantum
number of the initial QTT.

The construction only requires that the two bits of the same scale are
neighbors, so the ordering of the scales and of the spatial directions can be
chosen freely. Within each direction, we order the bits from
the finest scale to the coarsest, and we place the $x$, $y$, and $z$ bits one
after another, which we find gives a smaller
bond dimension for the Coulomb interaction.

\section{Born--Oppenheimer ground state}
\label{sec:bo}

\begin{figure*}[tb]
    \centering
    \includegraphics[width=\linewidth]{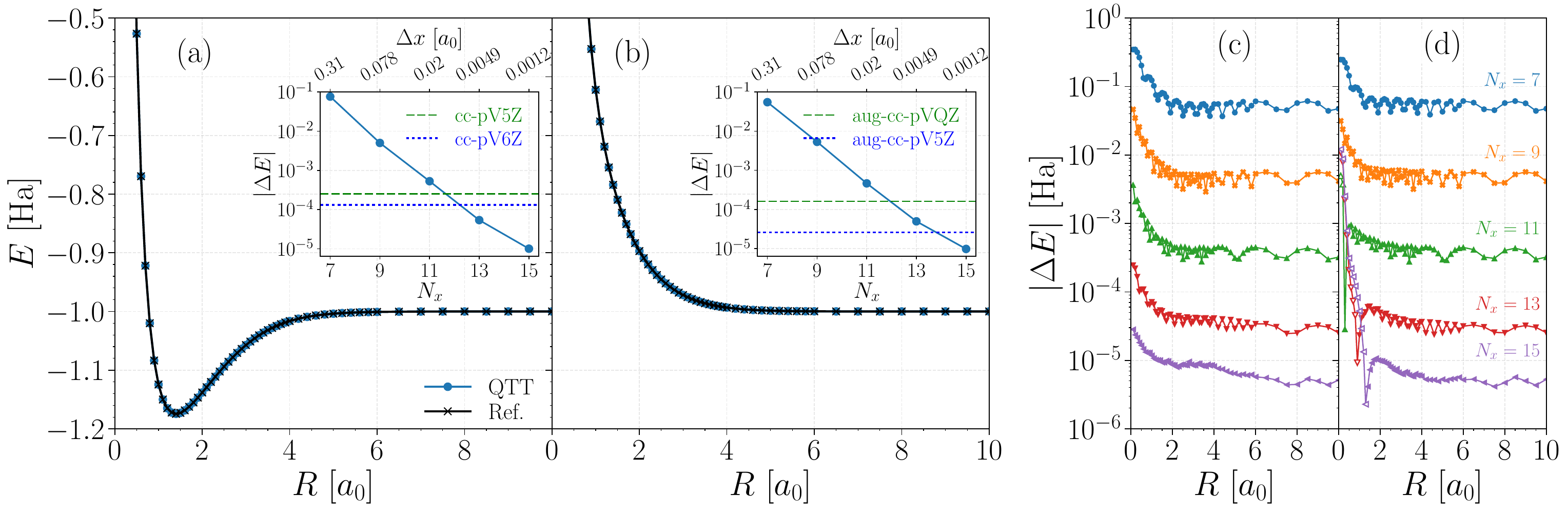}
    \caption{Born--Oppenheimer energy of H$_2$. (a), (b) Energy versus the
    internuclear distance $R$ for $N_x=15$ in (a) the singlet and (b) the
    triplet sector, compared with the near-exact reference potentials of the
    $X\,^1\Sigma_g^+$ state~\cite{PhysRevA.82.032509} and of the
    $b\,^3\Sigma_u^+$ state~\cite{PhysRevA.83.042510}. Insets: error at
    $R=1.4$ in (a) and at $R=2.0$ in (b) versus $N_x$, with the grid spacing
    $\Delta x$ on the upper axis; horizontal lines mark the errors of the
    quoted Gaussian basis sets at the same $R$. (c), (d) Deviation
    $|\Delta E|$ from the reference potential versus $R$ at each resolution
    $N_x$, for (c) the singlet and (d) the triplet. Open markers indicate
    points at which the computed energy lies below the reference (see
    Appendix~\ref{app:inversion}).}
    \label{fig:bo_energy}
\end{figure*}

Within the BO approximation, the two protons are fixed at $\pm R/2$ along $x$
and only the two electrons are treated quantum mechanically. The wave function
therefore depends on six coordinates. The spatially symmetric sector contains
the singlet ground state, and the antisymmetric sector contains the lowest
triplet state. Both states are obtained
from the same Hamiltonian and differ only in the $\mathbb{Z}_2$ quantum number
of the initial QTT. Because the sector is selected exactly, the
triplet state is computed as the ground state of its sector, and no
orthogonalization against the singlet state is needed.

Figure~\ref{fig:bo_energy} shows the energy as a function of the
internuclear distance $R$ on a grid with spacing
$\Delta x\approx1.2\times10^{-3}$. The near-exact reference potentials of the
$X\,^1\Sigma_g^+$ state~\cite{PhysRevA.82.032509} and of the
$b\,^3\Sigma_u^+$ state~\cite{PhysRevA.83.042510} are shown for comparison.
For both sectors, the computed energy is in excellent agreement with the
reference and is indistinguishable from it on the scale of the plot. The insets show the
error as a function of the resolution at $R=1.4$ for the singlet, which is
near its equilibrium, and at $R=2.0$ for the triplet. The error decreases by about
an order of magnitude when the grid spacing is reduced by a factor of four,
and
reaches about $10^{-5}$~Ha for both states at the smallest spacing.

For comparison, the horizontal lines in the insets show the errors of the
Gaussian basis sets cc-pV5Z and cc-pV6Z for the singlet, and aug-cc-pVQZ and
aug-cc-pV5Z for the
triplet~\cite{10.1063/1.456153,10.1063/1.466884,10.1063/1.462569}, at the same
bond lengths. Because the QTT can approach the fine-grid limit efficiently, the
basis-set error can be removed systematically. As a result, the QTT energies
become more accurate than those of these Gaussian basis sets once the grid
is sufficiently fine.

Figures~\ref{fig:bo_energy}(c) and \ref{fig:bo_energy}(d) show the error as a function of $R$ at each
resolution. The error is almost independent of the bond length, which
shows that the QTT converges equally well at all $R$.
For the triplet state at $R\lesssim1$, the computed energy lies below the
reference, as indicated by the open markers in Fig.~\ref{fig:bo_energy}(d). This
is because the lowest state of the antisymmetric sector at small $R$ is not a
pure odd-parity state under spatial inversion, as $b\,^3\Sigma_u^+$ is.
Further details are given in Appendix~\ref{app:inversion}.

The calculations are performed in the box $x\in[-20,20]$ and
$y,z\in[-10,10]$, with $N_x=7$ to $15$ bits along the bond direction and
$N_y=N_z=N_x-1$ bits in the transverse directions. Each term of the Hamiltonian
is compressed with a singular-value cutoff of $10^{-14}$. On the finest grid, $N_x=15$, the MPOs of the
electron--nucleus potential and of the electron--electron interaction have
bond dimensions of about $90$ and $130$, respectively. At each resolution, the bond dimension of the
wave function is increased until the energy is converged, reaching $D=210$ at
$N_x=15$.

\section{Beyond the Born--Oppenheimer approximation}
\label{sec:nonbo}

\begin{figure*}[tb]
    \centering
    \includegraphics[width=\linewidth]{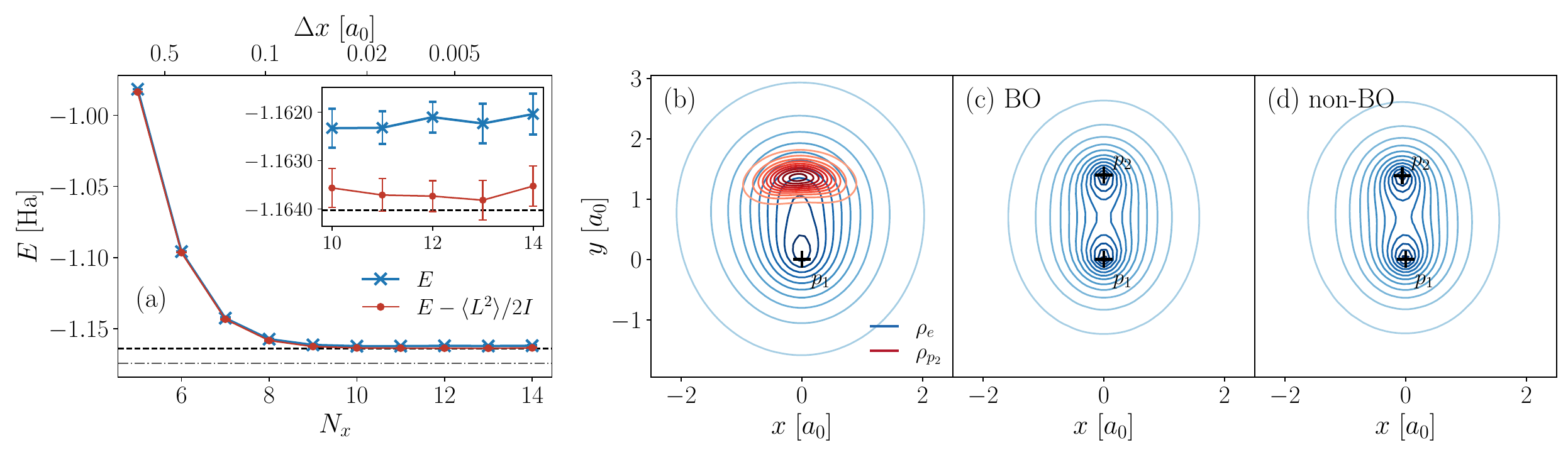}
    \caption{Non-BO ground state of H$_2$. (a) Energy versus the number
    of bits per dimension $N_x$, extrapolated to zero truncation error; every
    coordinate carries the same number of bits, $N_x=N_y=N_z$, and the upper
    axis gives the corresponding electronic grid spacing $\Delta x$. Red
    points include the rigid-rotor correction $-\langle \hat{L}^2\rangle/2I$
    with $I=\mu_p\langle R^2\rangle$. Dashed line: non-BO energy reference
    from Ref.~\cite{Bubin2009}, $E=-1.164025$~Ha. Dash-dotted line: BO energy
    at the equilibrium proton distance $R=1.4011$ from Ref.~\cite{Sims2006},
    $E=-1.174476$~Ha. Their separation is the nuclear zero-point energy.
    Inset: enlargement of the saturated region $N_x\geq 10$. (b)--(d) Density
    contours in the $z=0$ plane; black crosses mark the protons. (b) Electron
    density $\rho_e$ (blue) and proton density $\rho_{p_2}$ (red) of the
    non-BO ground state at $N=12$, with the origin on $p_1$. (c) BO electron
    density at $R=1.4$. (d) Conditional electron density at $N=12$, with
    $\mathbf{R}_2$ projected onto the grid point of largest $\rho_{p_2}$, at
    a separation of $1.39$. All densities are evaluated on $256$ points per
    direction, and the contours are drawn at $5\%$--$95\%$ of each panel's
    maximum.}
    \label{fig:nonbo_energy}
\end{figure*}

\subsection{Internal-coordinate formulation}
\label{sec:nonbo:setup}

We now go beyond the BO approximation and include the motion of the protons.
We place the origin at one of the protons, $p_1$, and describe the molecule by
the positions of the two electrons, $\mathbf{r}_1$ and $\mathbf{r}_2$, and of
the second proton, $\mathbf{R}_2$, all measured from $p_1$. The resulting
Hamiltonian reads
\begin{align}
  H = &-\frac{1}{2\mu_e}\left(\nabla_1^2+\nabla_2^2\right)
      -\frac{1}{2\mu_p}\nabla_{R_2}^2
      \nonumber\\
      &-\frac{1}{M}\left[\nabla_1\!\cdot\!\nabla_2
        +\left(\nabla_1+\nabla_2\right)\!\cdot\!\nabla_{R_2}\right]
      \nonumber\\
      &-\frac{1}{r_1}-\frac{1}{r_2}
       -\frac{1}{|\mathbf{r}_1-\mathbf{R}_2|}
       -\frac{1}{|\mathbf{r}_2-\mathbf{R}_2|}
      \nonumber\\
      &+\frac{1}{|\mathbf{r}_1-\mathbf{r}_2|}+\frac{1}{R_2}
  \label{eq:H_internal}
\end{align}
where $M$ is the proton mass, and $\mu_e=M/(1+M)$ and $\mu_p=M/2$ are the
reduced masses of an electron and of the second proton. The terms in the
second line describe the mass polarization that arises from the change of
variables. The remaining terms are the Coulomb attraction between each electron
and the two protons, the electron--electron repulsion, and the proton--proton
repulsion.

Although the change of variables is exact, the two protons are no longer
treated equally in these coordinates, and the exchange symmetry between them
is not encoded as a quantum number as in Sec.~\ref{sec:symmetry}. The exact ground state of
Eq.~\eqref{eq:H_internal} is nevertheless symmetric under this exchange, so
that the symmetry is recovered when the calculation converges to the
exact ground state.

In the QTT, each of the nine coordinates is discretized on a uniform grid of $2^N$ points, with the same
number of bits in every direction, $N_x=N_y=N_z=N$. The box sizes are chosen according to the spread of
each particle, $\pm 12\,a_0$ for the electrons and $\pm 3\,a_0$ for the proton.
The electronic grid spacing is therefore $\Delta x_e = 24/(2^N-1)$, and the
proton grid is four times finer.
The
ground state is obtained by DMRG with bond dimensions up to $D=256$.
At each $N$, we extrapolate the energy linearly in the truncation
error to zero, and quote
$\tfrac{1}{2}|E_{D_\mathrm{max}}-E_{\mathrm{fit}}|$ as the uncertainty of the
extrapolation, which is shown as the error bars in
Fig.~\ref{fig:nonbo_energy}(a). The remaining dependence on $N$ is then mainly a grid effect.

\subsection{Convergence of the total energy}
\label{sec:nonbo:energy}

Figure~\ref{fig:nonbo_energy}(a) shows how the ground-state energy approaches the
reference value of Ref.~\cite{Bubin2009}, $E=-1.164025$~Ha, as the grid is
refined. The energy
decreases monotonically up to $N\simeq 10$ and saturates beyond it. It lies
about $10^{-2}$~Ha above the BO energy at the equilibrium proton
distance~\cite{Sims2006}, and this difference is the zero-point energy of the
nuclear motion. The shift is an order of magnitude larger than the residual
grid error on the finest grids, so the calculation resolves the nuclear
zero-point energy.

A systematic error nevertheless remains. As shown in the inset of
Fig.~\ref{fig:nonbo_energy}(a), the converged energy still lies about $0.002$~Ha
above the reference. One source of this offset is the angular momentum.
Because the Hamiltonian is rotationally symmetric, the exact ground state has
$L=0$, whereas the computed state retains a finite
$\langle \hat{L}^2\rangle$ and therefore a higher energy. The same symmetry
breaking is visible in the proton density in Fig.~\ref{fig:nonbo_energy}(b),
where the second proton is localized along one particular
direction instead of being distributed uniformly in all directions. This symmetry breaking likely originates from the limited bond
dimension, since a state with a fixed orientation is less entangled than the
rotationally symmetric ground state.

The excess energy caused by the broken rotational symmetry can be estimated
by the rigid-rotor energy $\langle \hat{L}^2\rangle/2I$. Subtracting it
brings the energy close to the reference at large $N$, as shown by the red
points in the inset of Fig.~\ref{fig:nonbo_energy}(a). Here, the moment of inertia
$I=\mu_p\langle R^2\rangle$ is taken from the protons alone, where $\mu_p$ is
the reduced mass of the second proton defined above. The contribution of the
electrons is negligible because of their much smaller mass.

\subsection{Electron and proton densities}
\label{sec:nonbo:density}

Figure~\ref{fig:nonbo_energy}(b) shows the electron density $\rho_e$ (two
electrons) together with the proton density $\rho_{p_2}$ (one proton) in the
$z=0$ plane. The spreading of
the proton density directly reflects the nuclear zero-point motion neglected
in the BO approximation. The asymmetry of the proton and electron densities
originates from our choice of coordinates, in which $p_1$ is fixed at the
origin whereas $p_2$ is distributed around its equilibrium position. To compare
with the electron density of a BO calculation, we project $\mathbf{R}_2$ onto
the grid point where the proton density is largest, and renormalize the
resulting conditional electron density. This point lies at a separation of
$1.39$, close to the BO equilibrium value $R_{\rm eq}=1.40$.

Figures~\ref{fig:nonbo_energy}(c) and \ref{fig:nonbo_energy}(d) compare the
two densities. The conditional density is symmetric about the bond center and
agrees closely with the BO density, both in shape and in the positions of the
two centers. The non-BO wave function therefore reproduces the BO electronic structure,
even though the motion of the protons is included.

\section{Real-time dynamics in a laser pulse}
\label{sec:dynamics}

Finally, we benchmark the dynamical response of the H$_2$ molecule to a laser
pulse. Following
Refs.~\cite{Nys2024,Hou_2026,%
fu2026stableaccurateelectrondynamics}, we consider the molecule stretched to
$R=2.8$, about twice the equilibrium bond length, where the electronic
structure is strongly correlated, and propagate its BO ground state
(Sec.~\ref{sec:bo}) in time. The field is polarized along the bond, and the
Hamiltonian is
\begin{equation}
  H(t) = H_0 + E(t)\,X, \qquad X = x_1 + x_2,
  \label{eq:H_laser}
\end{equation}
with $E(t)=-F_A\,f(t)\sin\omega t$, $\omega=0.1$, and the trapezoidal envelope
\begin{equation}
  f(t)=
  \begin{cases}
    t/T,   & 0\le t<T,\\
    1,     & T\le t<2T,\\
    3-t/T, & 2T\le t<3T,\\
    0,     & t\ge 3T,
  \end{cases}
  \label{eq:envelope}
\end{equation}
where $T=2\pi/\omega$.
We consider two field amplitudes, a weak field with $F_A=0.005$ and a strong
field with $F_A=0.07$. In both cases, we characterize the response by the
induced dipole $\mu_x(t)=-\langle X\rangle_t+\langle X\rangle_0$.

We evolve the state with TDVP. The weak-field
calculation uses the two-site update, in which the bond dimension is set by a
cutoff $\epsilon$ on the singular values of the wave function. In the strong field the two-site update becomes too expensive, and we instead
use the one-site update and enlarge the basis by the global subspace
expansion~\cite{PhysRevB.102.094315} before each step, truncating with the
cutoff $\epsilon$ and a maximum bond dimension $D_{\max}$ during the
update.

\begin{figure}[tb]
    \centering
    \includegraphics[width=\linewidth]{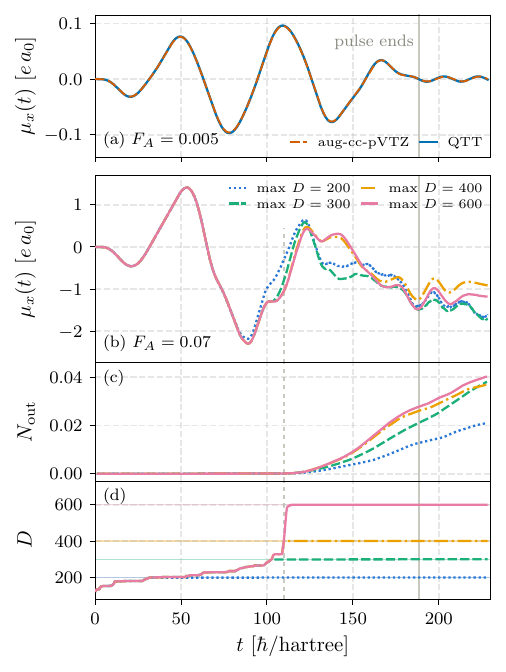}
    \caption{Induced dipole of H$_2$ at $R=2.8$ in a pulse with
    $\omega=0.1$; the vertical line marks the end of the pulse
    and the dashed vertical line in (b)--(d) marks $t=110$.
    (a) Weak field, $F_A=0.005$: QTT with $N_x=9$, $\Delta t=0.1$, and
    $\epsilon=10^{-4}$, compared with TD-FCI in the aug-cc-pVTZ basis.
    (b) Strong field, $F_A=0.07$: QTT with $N_x=13$, $\Delta t=0.02$, and
    $\epsilon=10^{-5}$, for four values of $D_{\max}$.
    (c) Number of electrons in the outer $20\%$ of the box
    ($|x|>128$ or $|y|,|z|>32$) for the same runs.
    (d) Maximum bond dimension of the same runs.}
    \label{fig:dynamics}
\end{figure}

In the weak field, the electronic wave function is weakly perturbed from the ground state, so that a Gaussian basis is expected
to be accurate. As shown in
Fig.~\ref{fig:dynamics}(a), the induced dipole in our calculation is in
excellent agreement with the time-dependent full configuration interaction
(TD-FCI) result in the aug-cc-pVTZ
basis~\cite{10.1063/1.456153,10.1063/1.462569}, obtained with
PySCF~\cite{10.1063/5.0006074}. This agreement indicates that the
calculation is well converged. The bond dimension
remains at about $100$ throughout the simulation, so the state stays weakly
entangled. The calculation uses the box
$x\in[-20,20]$, $y,z\in[-10,10]$ with $N_x=9$ and $N_y=N_z=8$, which gives a grid
spacing of $\Delta x=0.078$.

The strong field is more challenging, as the electrons respond more strongly
and the dynamics goes beyond the perturbative regime. The induced dipole is
shown in Fig.~\ref{fig:dynamics}(b) for four values of $D_{\max}$, and the
corresponding bond dimension in Fig.~\ref{fig:dynamics}(d). For
$t\lesssim110$, the bond dimension does not reach $D_{\max}$, and the
results are reliable at the level of the singular-value cutoff
$\epsilon=10^{-5}$. Beyond this time window, the bond dimension rises rapidly
and is truncated to $D_{\max}$. The results in this regime are therefore no
longer converged with respect to $D_{\max}$, as seen in
Fig.~\ref{fig:dynamics}(b). The rapid rise of the bond dimension is associated with the ionized part of
the wave function, which spreads toward the edge of the box. This is seen in Fig.~\ref{fig:dynamics}(c), which shows the number of
electrons in the outer $20\%$ of the box ($|x|>128$ or
$|y|,|z|>32$): it starts to grow at roughly the same time as the bond
dimension rises.

The
strong-field calculation uses the box $x\in[-160,160]$,
$y,z\in[-40,40]$ with $N_x=13$ and $N_y=N_z=11$, which gives a grid
spacing of $\Delta x=0.039$. Although the box is much larger and the grid
spacing is halved, the chain length increases only from $25$ to $35$ sites,
owing to the logarithmic scaling of the quantics representation.

\begin{figure}[tb]
    \centering
    \includegraphics[width=\linewidth]{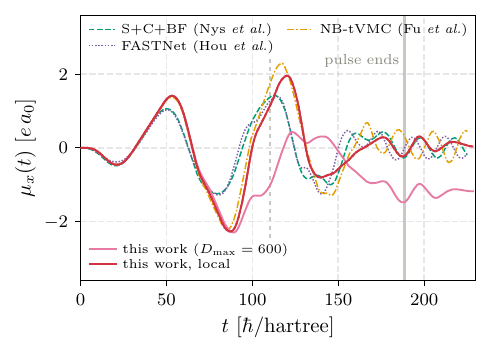}
    \caption{Induced dipole in the strong field, $F_A=0.07$,
    compared with the neural-network results of
    Refs.~\cite{Nys2024} (green),
    \cite{fu2026stableaccurateelectrondynamics} (orange), and
    \cite{Hou_2026} (purple). Pink curve:
    this work, the run of Fig.~\ref{fig:dynamics}(b) with $D_{\max}=600$. Red
    curve: the local dipole, i.e., the dipole of the same state restricted to the region
    $|x|<20$, $|y|,|z|<10$ around the molecule. The
    dashed vertical line marks $t=110$.}
    \label{fig:dynamics_compare}
\end{figure}

We then compare our strong-field results with three different
neural-network calculations~\cite{Nys2024,Hou_2026,%
fu2026stableaccurateelectrondynamics}, as shown in
Fig.~\ref{fig:dynamics_compare}. The neural-network results show significant
discrepancies even for $t<110$, which illustrates the difficulty of simulating
the strong-field dynamics of this system. Our result (pink curve) agrees very
well with Ref.~\cite{fu2026stableaccurateelectrondynamics} for $t\lesssim90$,
but deviates from all the neural-network results at later times. However, if we
restrict the dipole to the region close to the molecule ($|x|<20$ and
$|y|,|z|<10$), the agreement with
Ref.~\cite{fu2026stableaccurateelectrondynamics} is largely restored (red
curve), and this local dipole oscillates about zero after the pulse. This suggests that the deviation
is caused by the ionized part of the wave function. Because the dipole weights the
electron density by its distance from the molecule, a small amount of density
far from the molecule contributes substantially.
This picture is further supported by a calculation in a
smaller box, which is roughly consistent with the local dipole obtained from
the large box. In addition, the local dipole depends only weakly on
$D_{\max}$, in contrast to the full dipole
(Appendix~\ref{app:smallbox}).

In the QTT approach, the wave function is represented on a real-space grid,
and the accuracy is controlled by the grid spacing, the box size, and the bond
dimension. Each of them can be improved systematically, so that the
calculation converges toward the complete-basis-set limit. Our result
therefore provides a reliable description of the dynamics at least up
to $t\approx110$ and can serve as a benchmark for future studies.

\section{Summary and outlook}
\label{sec:summary}

In summary, we demonstrate that the quantics tensor train with the exchange
parity encoded as a $\mathbb{Z}_2$ quantum number describes the ground states
and the dynamics of the hydrogen molecule accurately. Within the BO approximation, the singlet
ground state and the lowest triplet state are each obtained as the ground
state of its own parity sector, and their energies converge systematically
with the grid resolution to an accuracy of $10^{-5}$~Ha. Beyond the BO
approximation, we treat the protons as quantum particles, which resolves the
nuclear zero-point energy and gives direct access to the proton density.

The approach also captures the real-time dynamics in a laser pulse from the
perturbative to the strong-field regime. In the weak field the results are well converged and
agree with TD-FCI. In the strong field our results are converged up to
intermediate times and provide a reliable benchmark for future studies within
this time window. They deviate from previous neural-network calculations,
and the deviation originates from the ionized part of the wave function.

A natural next step is the extension to more than two identical particles
per species, for which several routes are possible. One is to impose the full
permutation symmetry $S_N$ as a non-Abelian symmetry of the tensor train,
where the quantum number is defined for the $N$ particles at each length
scale. Others are to enforce the symmetry by a penalty
term~\cite{mmwh-bjpn} or by a constraint that orders the particle
coordinates~\cite{LiWaintal2026}. We expect these developments to extend the approach to
systems of a few particles. This would open the way to a quantitative
understanding of small atoms and molecules, from nuclear quantum effects to
correlated real-time dynamics, with systematically controllable accuracy.

\begin{acknowledgments}
Qian-Can Chen thanks Wei-Xhun Kao for a presentation on the
Hartree--Fock method and the local density approximation.
Chia-Min Chung thanks the Center for Theoretical and Computational
Physics at National Yang Ming Chiao Tung University for its full support.
Chia-Min Chung acknowledges support from Taiwan's
National Science and Technology Council under Grant
Nos.~114-2628-M-A49-007-MY3 and 115-2124-M-007-015.
Ian P.~McCulloch acknowledges support from Taiwan's
National Science and Technology Council under Grant No.~115-2112-M-007-050-MY3.
\end{acknowledgments}

\section*{Author Contributions}
Qian-Can Chen developed the main numerical code and performed the DMRG
calculations for the hydrogen molecule within the Born--Oppenheimer
approximation. Yue Qiu provided the corresponding full configuration interaction
(FCI) results. Ian P.~McCulloch validated the numerical implementation and improved
its computational efficiency. Chia-Min Chung proposed the exchange-symmetry
formulation, performed the calculations beyond the Born--Oppenheimer
approximation with quantum protons, and wrote the manuscript. Qian-Can Chen and
Chia-Min Chung jointly carried out the real-time dynamics calculations using TDVP.

\section*{AI Use Disclosure}
The authors used Claude (Anthropic) in the preparation of this work. For the
calculations, it helped to optimize parts of the simulation code, to write the
scripts that run the calculations and that process and plot the data, and to
run the computational jobs. For the manuscript, it helped to draft and revise
the text. The AI was used under the direction of the authors. The authors
reviewed, validated and critically assessed all AI-assisted outputs and take
full responsibility for the content of the manuscript.

\appendix

\section{Inversion symmetry of the triplet sector}
\label{app:inversion}

For $R\lesssim1$, the computed energy of the triplet state lies below the
reference, as indicated by the open markers in Fig.~\ref{fig:bo_energy}(d).
The reason is that the $\mathbb{Z}_2$ quantum number fixes the exchange parity
but not the parity under spatial inversion, which is an independent symmetry.
The $b\,^3\Sigma_u^+$ state is odd under inversion. As $R\to0$, however, the
molecule approaches the united atom He, whose lowest spatially antisymmetric
state, $1s2s\,^3S$, is even under inversion. At small $R$, the lowest state of
the antisymmetric sector is therefore not $b\,^3\Sigma_u^+$, and the computed
state differs from the state described by the reference curve.

\begin{figure}[tb]
    \centering
    \includegraphics[width=\linewidth]{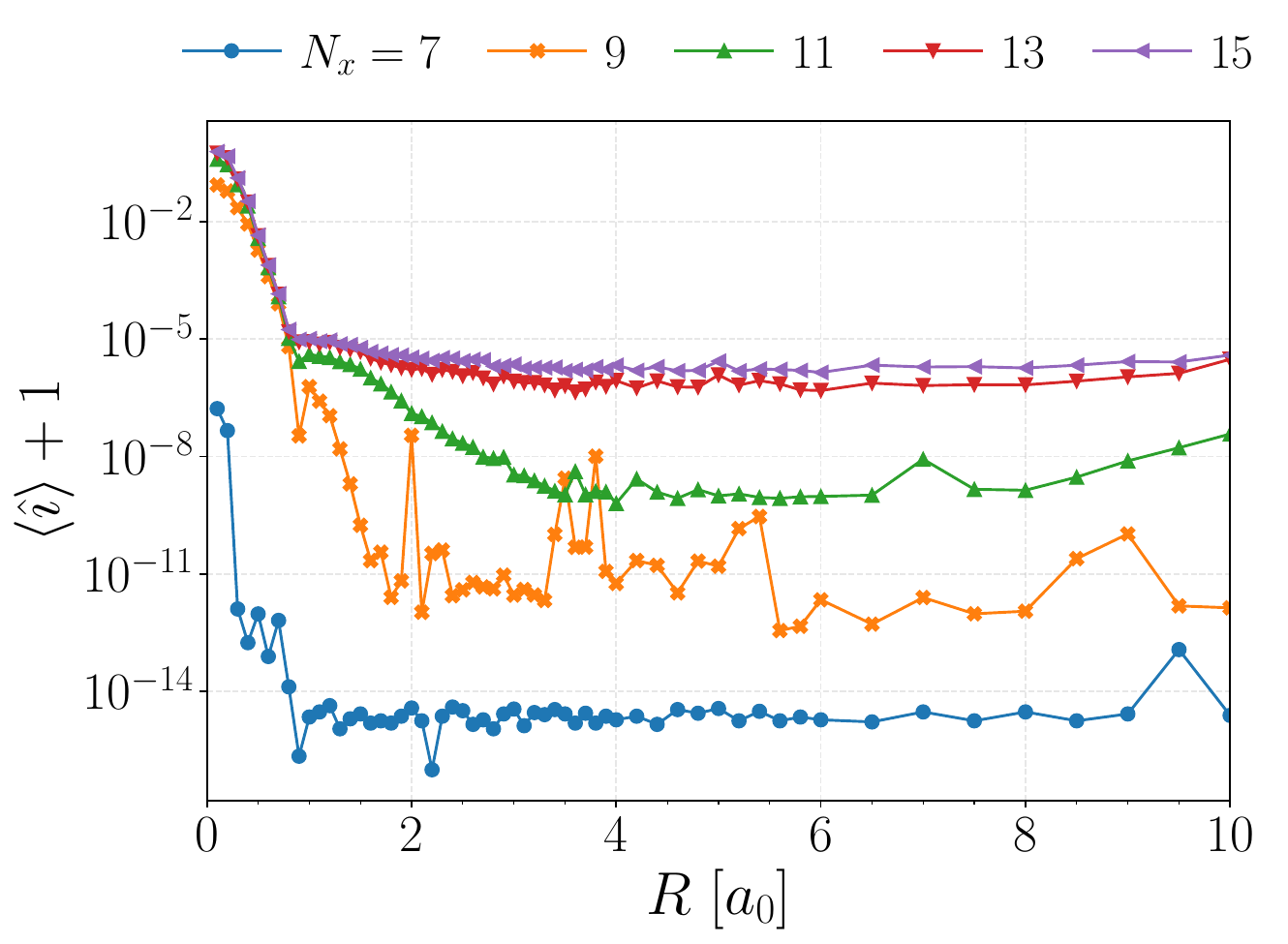}
    \caption{Loss of inversion symmetry in the exchange-antisymmetric sector:
    $\langle\hat{\imath}\rangle+1$ against the internuclear distance, one
    curve per resolution. The exact $b\,^3\Sigma_u^+$ state has
    $\langle\hat{\imath}\rangle=-1$, so the plotted quantity vanishes for it.
    Colors and markers match those of Figs.~\ref{fig:bo_energy}(c) and \ref{fig:bo_energy}(d).}
    \label{fig:inversion}
\end{figure}

To verify this, we measure the inversion parity
$\langle\hat{\imath}\rangle$ of the computed state, where $\hat{\imath}$ maps
$\mathbf{r}\to-\mathbf{r}$ for both electrons with respect to the bond center.
On the quantics grid, the inversion corresponds to flipping every bit and is
therefore exact. Figure~\ref{fig:inversion} shows
$\langle\hat{\imath}\rangle+1$, which vanishes for a state of odd inversion
parity. For $R\gtrsim1$, it is at most of order $10^{-5}$ on the finest grids,
whereas for $R\lesssim1$ it rises steeply and reaches $0.61$ at $R=0.1$ for
$N_x=15$. The onset of this rise coincides with the onset of the deviation in
Fig.~\ref{fig:bo_energy}(d).

\section{Box-size dependence of the strong-field dipole}
\label{app:smallbox}

\begin{figure}[tb]
    \centering
    \includegraphics[width=\linewidth]{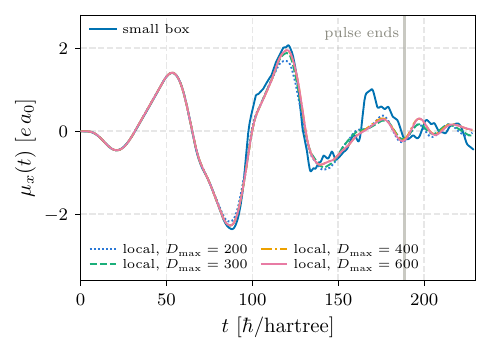}
    \caption{Induced dipole in the strong field,
    $F_A=0.07$, calculated in the small box, $x\in[-20,20]$ and
    $y,z\in[-10,10]$, compared with the local dipole of the large-box
    calculations of Fig.~\ref{fig:dynamics}(b) for the four values of
    $D_{\max}$. The local dipole is evaluated over the region of the small
    box.}
    \label{fig:dynamics_smallbox}
\end{figure}

To examine how the strong-field result depends on the box, we repeat the
calculation in a smaller box, $x\in[-20,20]$ and $y,z\in[-10,10]$ with
$N_x=9$ and $N_y=N_z=8$, the same as in the weak-field calculation, using the
two-site update with $\epsilon=10^{-4}$ and $\Delta t=0.01$.
In Fig.~\ref{fig:dynamics_smallbox}, the small-box result is compared with the
local dipole obtained from the large-box calculation but restricted to the
region of the small box. The two results are
roughly consistent with each other, and the local dipole depends only weakly on
$D_{\max}$.
This supports the picture that the dynamics near the molecule is well
described,
and that the dependence of the full dipole on $D_{\max}$ originates from the
ionized part of the wave function.

\bibliographystyle{apsrev4-2}
\bibliography{h2}

\end{document}